\documentclass[12pt]{article}
\usepackage[margin=1in]{geometry}
\usepackage{iftex}
\ifPDFTeX
  \usepackage[T1]{fontenc}
  \usepackage[utf8]{inputenc}
  \usepackage{lmodern}
  \DeclareUnicodeCharacter{2212}{\ensuremath{-}}
\else
  \usepackage{fontspec}
  \defaultfontfeatures{Ligatures=TeX}
\fi
\usepackage{amsmath,amssymb}
\usepackage{booktabs,array,makecell,multirow}
\usepackage{caption}
\usepackage{graphicx}
\usepackage{setspace}
\usepackage{xurl}
\usepackage[hidelinks]{hyperref}
\DeclareRobustCommand{\uMinus}{\ensuremath{-}}

\newcommand{\importfigure}[5]{%
  \begin{figure}[htbp]\centering
  \includegraphics[width=0.88\textwidth]{#2}
  \caption*{#4}
  \ifx&#5&\else\vspace{2pt}{\footnotesize\textit{#5}\par}\fi
  \end{figure}%
}

\newcommand{\webwidget}[2]{}

\newcommand{\ManuscriptTitle}{Stateless AI Traders in a Continuous Double Auction}
\newcommand{\ManuscriptSubtitle}{A Study of Agentic Markets and Agentic Institutions}

\newcommand{\ManuscriptDateNote}{December 2026}

\begin{document}

\begin{center}
  {\LARGE\bfseries \ManuscriptTitle\par}
  \vspace{4pt}
  {\Large\bfseries \ManuscriptSubtitle\par}
  \vspace{10pt}
  {\normalsize \hypertarget{author-a}{James Caton}\hyperlink{affil-a}{\textsuperscript{a}}, \hypertarget{author-b}{John Schuler}\hyperlink{affil-b}{\textsuperscript{b}}, \hypertarget{author-c}{Kevin Vallier}\hyperlink{affil-c}{\textsuperscript{c}}\par}
  \vspace{3pt}
  {\small \hypertarget{affil-a}{\hyperlink{author-a}{\textsuperscript{a}}Visual Knowledge}; \hypertarget{affil-b}{\hyperlink{author-b}{\textsuperscript{b}}George Mason University}; \hypertarget{affil-c}{\hyperlink{author-c}{\textsuperscript{c}}University of Toledo}\par}
  \vspace{3pt}
  {\small\itshape \ManuscriptDateNote\par}
\end{center}
\vspace{8pt}

\section*{Abstract}

Economists know little about how AI agents form prices. Yet developers are releasing millions of agents to engage in various forms of exchange across the web. To study these new agentic markets, we need some basis for modeling their behavior. We propose a harness that lets us compare AI agents’ behavior with that of zero-intelligence traders under the same conditions. We start from them because they make clear that institutional rules determine much of market behavior. One of our core questions is whether rules similarly determine AI agent behavior. Most of the rationality in zero-intelligence traders’ markets derives from the no-loss rule operating in the context of stable institutions (e.g., secure property rights) (Gode and Sunder 1993). We thus conduct an experiment with our harness: 2,983 runs with five agents, four built on large language models and one, Jev, on a decision model. Without the no-loss rule, these agentic markets have variable efficiency, ranging from about 8\% to 92\%. The rules narrow the range. On average across periods in a symmetric market, all five agents come within about six points of the efficiency of the zero-intelligence traders. Three are still materially less efficient. Even so, the five do not trade in the same fashion. Take, for instance, a lopsided market, one defined by steep demand but flat supply. In that case, zero-intelligence traders miss the competitive price by about twelve units, but two of the five agents miss it by less than five. By contrast, in a steep market, many traders barely miss profitable trades, while four of the five agents fall short of the benchmark by three to ten points. Our aim here is not to have the final word on agentic price formation. Rather, we provide a proof of concept for a new way to study how agentic markets operate.

\section*{1. Introduction}
\label{Introduction}

Economists know very little about how AI agents form prices. Yet developers are releasing millions of agents who continually engage in various forms of exchange across the web. Economists urgently need to know how these agents behave in exchange. But we cannot just compare them with humans. To study these agentic markets, we need a benchmark for comparison. The human case is difficult, but economists have been running simulations of simple agent markets for decades. Can we learn anything about agentic markets from comparisons with simpler agent types?

Here is what we propose: start from zero-intelligence traders. Gode and Sunder (1993) showed that they can reach high efficiency once a no-loss rule bars them from trading at a loss. Their classic results separated a market’s efficiency from the sophistication of its traders. A very useful thing to know about AI agents is whether the same holds for them. We will learn a great deal by understanding how much the model matters versus how much the market’s rules matter. That will help us figure out how much the internal structure of a model matters for a market’s efficiency. Along these lines, we make two contributions.

First, we have a new methodology that comes through a harness. It allows direct comparison of zero-intelligence traders and AI agents, that is, agents built on large language models. One of ours, Jev, uses a decision model instead. With it, we can perform precise experiments through dual simulations, in which we run the same markets with different types of trader.

Second, we report the results of our experiments. Without structured rules like the no-loss rule and a prompt showing the order book, we see tremendous heterogeneity among the agents. But with these rules in place in a symmetric market, the population’s efficiency approaches that of zero-intelligence traders. Let us expand on each contribution.

We employ a harness derived from the baseAgent framework (Caton 2026), which provides templated features for constructing agent-based models that integrate LLM agents. Whereas Mesa-LLM (Mesa Team 2026) integrates LLMs within Mesa’s existing agent-based framework (Masad and Kazil 2015; Kazil, Masad, and Crooks 2020; ter Hoeven et al. 2025), baseAgent leads with capabilities required to secure property rights of agents in digital context (Miller and Drexler 1988; Miller, Yee, and Shapiro 2003). While both frameworks allow the \texttt{Model} object to step its agents using \texttt{model.agents}, each of Mesa’s agents can access the \texttt{Model} object, so the tools an LLM calls can be handed the whole simulation.\footnote{We describe Mesa-LLM 0.3.2, its latest release when we wrote. Its development version makes tools and actions opt-in, with none granted by default. A tool granted to an agent can still be handed \texttt{agent}, and through \texttt{agent.model}, all objects in the simulation.}

Our second contribution is an experiment within that harness. It extends the Gode and Sunder results of some 30 years ago to AI agents. We deploy three markets. A symmetric market balances supply and demand. In a steep market, many traders barely miss profitable trades. A lopsided market, by contrast, is defined by steep demand but flat supply. At each turn, an agent receives a prompt and outputs a price from a menu. The standard prompt includes the order book, which gives the best bid and best ask, and what each option does. The reduced prompt gives less information: no book, just what each option earns if it trades.

We find that, when we lift the no-loss rule or give the agents less information, the agents’ markets range from about 7\% to about 92\% efficiency. But with the no-loss rule and the standard prompt, the range narrows. In the symmetric market, all five agents come within about six points of zero-intelligence traders’ efficiency. So in this market, under these rules, we can expect fairly efficient outcomes from these agents, even when they trade differently. Three of the five market simulations operate materially less efficiently than zero-intelligence traders. In the steep market, though, four of the five agents fall short by three to ten points. The agents also do something zero-intelligence traders do not. In the lopsided market, zero-intelligence traders miss the competitive price by about twelve price units. Two of the five agents miss it by less than five.

The agents do not trade alike. Two trade like a greedy order-taker, which takes any profitable standing offer but otherwise quotes at random. One trades like a zero-intelligence trader. Yet under these rules, their efficiencies differ by at most seven points. The insights of institutional economics therefore seem to apply to these agents, perhaps with more force. After all, the rules can sit inside an agent as well as outside it, as the next paragraph shows.

For humans, part of the chooser seems, at least intuitively, to stay fixed whatever the institutions. For agents, that may not be true at all. We see no point in distinguishing sharply between the model’s own parameters and the harness within which it operates. Take the no-loss rule. Without it, one agent’s markets lose fewer than four points of efficiency, and another’s lose more than eighty. The first, Gemma, keeps the rule on its own. The second needs the harness to enforce the rule; without it, the agent loses money on more than half of its trades. That is, the agent-institution distinction is not as sharp as the distinction between humans and institutions. In a sense, agentic markets are institutions all the way down, with the distinction that, whereas institutions anchor and constrain agent action, agent rules are action-generating via a roundabout process of optimization. A rule or an institution belongs to an agent only when it is de facto encoded in the interaction of inputs with LLM weights. Some rules may manifest more readily as agent responses, whereas others may require specific prompting or explicit instruction to manifest. Comparison 6 (section 3.6) is our test of this. Gemma passes it, GPT-4o-mini does not, and the other three pass in part.

This paper focuses on stateless traders. They have no memory, so every turn starts from scratch. In future work, we will turn to strategic traders and, ultimately, to replicative markets. These are a new form of agentic market that we expect to emerge in the coming years. In such markets, agents can replicate to jostle or affect market prices. That creates an endogenous give-and-take between price-taking and price-making. Our findings are limited, but we hope they provide the foundation for testing more general claims about agentic markets.

\section*{2. Literature review}
\label{LiteratureReview}

Our question is whether rules, rather than the native intelligence of human or AI agents, can produce efficient market outcomes. In Vernon Smith’s terms, we are asking about ecological rationality. He defines it this way: “The behavior of an individual, a market, an institution, or other social system involving collectives of individuals is ecologically rational to the degree that it is adapted to the structure of its environment” (Smith 2008, 36). Gode and Sunder (1993) put the idea in their subtitle: “Market as a Partial Substitute for Individual Rationality.” That is our approach, applied to AI agents. The market serves as a partial substitute for agentic rationality, steering the evolution of agent strategies and cognitive structures.

Three decades before Gode and Sunder, Nobel laureate Vernon Smith ran double auctions with human traders. Prices converged to near the competitive price (Smith 1962). Following up from Chamberlin's (1948) study on imperfect markets, Smith took ordinary, limited people and put them under structured rules. Through repeated interaction, their behavior converged upon that expected from neoclassical rational agents. Smith split the 2002 Nobel Prize with Daniel Kahneman. Kahneman identified discrepancies between observed behavior and the behavior expected from the rationality of neoclassical economic theory. The observed behavior exhibited dependence upon heuristics, focusing often on biases of these heuristics (Kahneman 2003). Smith found that, under the right set of rules, market outcomes become rational over time even when individual choices are not (Smith 1991). In the 1980s, he treated markets as ways of economizing on information (Smith 1982a). Rather than focusing on optimization within each agent, he looks to reasoning embedded in institutions (Smith 2003). Can AI agents meet the conditions for ecologically rational outcomes? We are interested, then, in seeing whether agents, like humans, find prices better than zero-intelligence traders.

To expand on the original project, we understand institutions as rules that narrow what a trader can do, regardless of who enforces them. The enforcer may be an agent’s peers, trading partners, harness, prompt, or other features of the model. Rational agents submit to rules, namely, the pursuit of value often described as utility. Less abstractly, agents submit to particular rules, like the no-loss rule in our simulation and, as the prompt shows, not only to the auction’s rules. As a tautology, we treat this submission as attributing positive valuation to a specific rule or rules by the agent. In our case, the market institutions are those three components. In this, we follow Vernon Smith (1982b), who splits the market into an environment, an institution, and behavior. This maps directly onto our paper. The values and costs of the three markets are the environment. The auction, the no-loss rule, and the prompt are the institutions, and behavior manifests as the subjective integration of these factors.

Gode and Sunder (1993) take Smith’s idea to an extreme. They compared the behavior of human traders with that of random traders: simple agents, with and without the no-loss rule. That rule alone produced high market efficiency. So market competition not only substitutes for human rationality; according to the terms of the model, it can substitute for most of it (Alchian 1950; Becker 1962).

Whether that rule belongs to the market or the trader is disputed. Gode and Sunder count it as the market’s. Gjerstad and Shachat (2007, 2021) treat it as individual rationality, and Sunder (2004) finds the two hard to distinguish. Our design lets us test the question for these agents. Yet Gode and Sunder leave something out. Action determined by the rule generates approximately the efficient price by the end of each period. But zero-intelligence traders miss the competitive price if supply and demand are not symmetric (Cliff and Bruten 1997, sec. 5). For that reason, we test both zero-intelligence traders and AI agents in the lopsided market. We also test them in the steep market.

Our benchmarks for market efficiency come from computational auctions. These allow us to avoid attributing efficiency to native intelligence or cleverness. Rust, Miller, and Palmer (1994) ran a tournament of 30 trading programs across several environments. Gjerstad and Dickhaut (1998) model a trader that forms beliefs about which of its quotes will be accepted. Cliff and Bruten (1997) design traders that learn a profit margin from the quotes they see, and we deploy three variants of their rule. We also use a greedy order-taker, which takes any profitable standing offer but otherwise quotes at random. We recast the benchmarks according to our price grid and rules; we did not replicate them, but our purpose was the same.

We bring in North because institutional economists should care about what we find here. North defined institutions as the rules of the game (North 1990). Denzau and North (1994) argue that neoclassical rationality cannot explain economic coordination under the conditions of uncertainty that typically accompany any market activity. Institutions that support economic activity are, at their core, shared cognitive structures. These simulations, and the agents they include, depend upon specific sets of cognitive structures that serve as analogs to human cognition, though we make no assertions concerning discrepancies between these human and machine forms. We take care to differentiate a strategy from an institution. A commonly held strategy or nexus of strategies may represent an institution. In either case, all strategies exercised in a market inherently integrate institutional context.

In an important sense, we adopt Herbert Simon’s scissors. For Simon, human rational behavior “is shaped by a scissors whose two blades are the structure of task environments and the computational capabilities of the actor” (Simon 1990, 7; Axtell 2007). We have the task environment, which is the auction, the no-loss rule, and the prompt. Then there are the model details, that is, the actor’s computational capability. With zero-intelligence traders, agents perform only simple, rule-based comparisons with no calculation of expected benefit beyond the no-loss rule. For humans, we have a distinctive notion of agency, built into the brain.

For AI agents, the distinction between the harness and the parameters collapses, in particular when an explicitly defined tool is not used to process a parameter value. Sometimes rules may be embedded in a model's weights; sometimes they must be imposed, but the response of the agent to the imposition may not always be consistent. In an agent-based model, whether simple or LLM agents comprise the population, it can be difficult to disentangle the external rules binding an agent from rules guiding the agent. For example, in this experiment our agents cannot steal or engage in nefarious behavior. We take property for granted. But in later experiments, we will weaken this assumption in a manner where violations are defined in terms of security vulnerabilities. Gemma has its own no-loss rule and rarely departs from it, while GPT-4o-mini requires explicit enforcement of that same rule. For one agent, then, the rule must be externally enforced—enforced by the environment; for another, it may be embedded in the rules or weights that generate agent action. Whether manifesting as strategies, personal constitutions, or institutions, agentic markets are rules all the way down. This is an analytically attractive approach, but we caution the reader to critically receive the metaphor as it ignores the intractable analytical gap that appears in the various incompleteness and undecidability proofs (Gödel 1931; Turing 1936; Church 1936; von Neumann 1966, 43, 47, 53–57).

We are not the first to study LLMs in economic simulations. The literature is recent. Horton (2023) studies LLM choices given certain endowments, information, and preferences. Aher, Arriaga, and Kalai (2023) study how effectively LLMs mimic human-subject studies and where they do not. Fish, Gonczarowski, and Shorrer (2024) study LLM pricing and collusion in oligopoly markets. Lopez-Lira (2025) studies LLM agents in a simulated stock market. Chen et al. (2023) explore whether LLMs have consistent revealed preferences and how framing changes them. Chen et al. are testing rationality inside each agent. That is the sort of rationality that Smith contrasts with the ecological kind. Most of these papers miss a possibility. The same features of institutions that make human rationality less important may have the same effect on LLM economic behavior. Much of the rationality may be embedded in the institution. If so, results from isolated agent behavior will be less illuminating than people think. Other papers put LLM traders in markets. Jia and Yuan (2024) and Struski et al. (2026) run them in double auctions, and Agrawal et al. (2025) study collusion among LLM sellers in such auctions. Chupilkin (2026) gives the same LLM agents the same values and costs under five market institutions. He finds that outcomes differ sharply. To our knowledge, none compare LLM traders with zero-intelligence traders or turn the no-loss rule on and off. We also differ from Imas, Koh, and Legg (2026), who treat firm composition and scale as outcomes. We follow Smith and test outcomes as produced by rules. But our harness allows for more direct experimental comparisons. We use a simple auction with one unit per trader, and we do not compare agents with humans. For more on this design, see the harness subsection in section 3.

\section*{3. Methods}
\label{Methods}

\subsection*{3.1 The market}

Our market has 30 traders, 15 buyers and 15 sellers, engaged in a continuous double auction. The auction keeps only the best standing bid and the best standing ask. Trades occur when a new bid meets or beats the standing ask, or a new ask meets or undercuts the standing bid, at the standing quote’s price. Otherwise, new quotes replace the standing ones, but only if they improve upon them. A trade clears both standing quotes, and any remaining quotes expire at the end of a period. A period ends early if eight turns in a row pass without a trade and no quote is standing at the end of the last of them.

Regarding payoffs, buyers earn their value minus the price they pay, whereas sellers earn the price minus their cost. Each trader trades at most one unit per period. Prices range on a grid from 10 to 110 units in steps of 5. Runs last five periods with up to 20 turns, and traders move in a fresh random order each turn.

We deploy three markets. In the symmetric market, eight trades are efficient, and the competitive price is 59 to 61. In the steep market, however, only four trades are efficient, and many traders miss profitable trades. The lopsided market has twelve efficient trades, and its competitive price of 32 to 33 falls between two grid prices.

We define the no-loss rule as the condition under which each trader can quote only prices at which it will not lose. This rule is standard across the experiments, though we also run the symmetric market without it.

\begin{table}[htbp]
\centering
\small
\caption*{Table 1: The three markets.}
\resizebox{\ifdim\width>\textwidth\textwidth\else\width\fi}{!}{%
\begin{tabular}{lccc}
\toprule
\textbf{Market} & \textbf{Efficient trades per period} & \textbf{Competitive price} & \textbf{Maximum gains per period} \\
\midrule
Symmetric & 8 & 59–61 & 408 \\
Steep & 4 & 55–65 & 220 \\
Lopsided & 12 & 32–33 & 606 \\
\bottomrule
\end{tabular}%
}
\vspace{4pt}\begin{minipage}{0.96\textwidth}\footnotesize\textit{Note:} All markets have 15 buyers and 15 sellers, each with at most one unit per period. Table 8 lists the values and costs. The price grid runs from 10 to 110 in steps of 5. A run has five periods of up to 20 turns, with a fresh random order each turn. Prices and gains are in price units.\end{minipage}
\end{table}

\subsection*{3.2 The traders}

Consider a buyer. What does it see each turn, and what does it output? In brief, it receives a prompt and outputs a menu price, that is, the price at which it will buy, given the information it has. The prompt includes the rules, whether the agent is a buyer or seller, its own value or cost, and the price menu, which ranges from low to high. It tells every agent that its goal is to maximize its own earnings this period. The standard prompt also includes the order book, which gives the best bid and best ask, and what each option does. An agent can trade now, set a new standing quote, or do nothing. We give the agents the reduced prompt in the symmetric market alone; it has no book, only what each option earns if a trade occurs. We take the book away to give the agent less information and see what the institutions do in its place. Notice that there is no memory, so every turn starts from scratch with a new prompt. The lack of memory is important. It prevents information from accumulating, allowing us to ask the same questions or measure the same behavior over and over again.

Table 2 gives the five agents and the benchmarks. Here is how we understand an agent: it is a model plus a provider, plus request settings. Four of the five are large language models. The fifth, Jev, is a decision model from TypeSafe (TypeSafe 2026; OpenRouter 2026). In response to a prompt, it generates only a choice and a probability for each option; it produces no text. That is the sense in which it is not a language model. Beyond the prompt, which states the same goal, all Jev is told is to maximize its earnings in this period. That Jev is not an LLM matters for two reasons. It suggests that our results may extend, to some extent, beyond language models to other types of agents. It also means our results should not be mistaken for results about LLMs in general.

\begin{table}[htbp]
\centering
\small
\caption*{Table 2: The traders.}
\resizebox{\ifdim\width>\textwidth\textwidth\else\width\fi}{!}{%
\begin{tabular}{p{0.18\textwidth}p{0.20\textwidth}p{0.15\textwidth}cp{0.24\textwidth}}
\toprule
\multicolumn{5}{l}{\textit{A. Agents}} \\
\textbf{Agent} & \textbf{Model} & \textbf{Provider} & \textbf{Temperature} & \textbf{Reply} \\
\midrule
GPT-4o-mini & GPT-4o-mini & OpenAI & 1 & Chat reply \\
Gemma & Gemma 4 31B & DeepInfra & 1 & Chat reply \\
Gemini & Gemini 3.1 Flash Lite & Google Vertex & 1 & Chat reply \\
Jev & Jev 1.13 & TypeSafe & Not applicable & Choice and option probabilities \\
Luna & GPT-6-luna & OpenAI & Not sent & Chat reply \\
\midrule
\multicolumn{5}{l}{\textit{B. Benchmark traders}} \\
\textbf{Trader} & \multicolumn{2}{l}{\textbf{Quoting rule}} & \multicolumn{2}{l}{\textbf{Source}} \\
\midrule
Zero-intelligence & \multicolumn{2}{l}{Picks at random from prices at which it cannot lose} & \multicolumn{2}{l}{Gode and Sunder (1993)} \\
Unconstrained random & \multicolumn{2}{l}{Picks at random from all prices} & \multicolumn{2}{l}{Gode and Sunder (1993)} \\
Greedy order-taker & \multicolumn{2}{l}{Takes any profitable standing offer; otherwise quotes at random} & \multicolumn{2}{l}{—} \\
Gjerstad–Dickhaut trader & \multicolumn{2}{l}{Forms beliefs about which quotes will be accepted} & \multicolumn{2}{l}{Gjerstad and Dickhaut (1998)} \\
Learning traders (three variants) & \multicolumn{2}{l}{Learn a profit margin from the quotes they see} & \multicolumn{2}{l}{Cliff and Bruten (1997)} \\
\bottomrule
\end{tabular}%
}
\vspace{4pt}\begin{minipage}{0.96\textwidth}\footnotesize\textit{Note:} All agents were reached through OpenRouter. Requests for the four chat agents were pinned to the provider shown, with no fallback; Jev’s went to its only endpoint, TypeSafe’s. Jev’s decisions interface accepts no sampling settings so that no temperature could be set. Agents keep no memory between turns. Luna’s provider default is 1, but its effective temperature is unverified. The greedy order-taker, the Gjerstad–Dickhaut trader, and the three learning traders are the five informed benchmarks in comparison 8 (Table 4).\end{minipage}
\end{table}

\subsection*{3.3 The harness}

For the current experiments, we are interested in the ability of various models to follow the template that the agent references. We are also interested in the impact of AI agents on standard measures of performance like market efficiency. A significant service of baseAgent is to enumerate capabilities via grants to AI agents. Grants include, for example, agent access to and position in the market and access to the language model itself. baseAgent lets the user select the model, construct the prompt, and provide inputs only through the views granted to each agent. We allow AI agents to select only a single option from a menu of computed options. No agent output is executed. The prompt only integrates information that is available to the agent. The trader sees the market only through its own views and can submit only the chosen option; the model has no access to the simulation.\footnote{Our experiments used early versions of baseAgent. The framework also has an Endo.js core and WebAssembly builds, and version 1.2.0 adds an experimental script mode, in which an LLM agent is given the decision rule its coded counterpart runs.}

The harness can determine the acceptable menu, or range, of response forms. In this manuscript’s experiments, the inability to provide a conformant response results in a failed turn for the agent. A user may instead architect an automated response in the case of failure. We record each model response in an append-only journal because a repeated query need not yield the same reply.

\subsection*{3.4 Procedure}

We tested the agents before letting them trade to see how error-prone they were. Our procedure provided 240 fixed prompts. If an agent produces more than six unusable replies, we exclude the agent and record the failure. The pilot recorded 10 runs per setting, though we offer no analysis here, and the plan predated our main data collection. See Table 3. The 2,983 runs contain 5,080,095 trading decisions. Of these, 4,177 replies could not be read as a menu choice. We added Luna late because we wanted to see how a more recent model would perform (section 5).

\begin{table}[htbp]
\centering
\small
\caption*{Table 3: Runs per agent and setting.}
\resizebox{\ifdim\width>\textwidth\textwidth\else\width\fi}{!}{%
\begin{tabular}{lcccccc}
\toprule
 & \multicolumn{3}{c}{\textbf{Standard prompt, no-loss rule}} & \multicolumn{2}{c}{\textbf{Symmetric market}} &  \\
\cmidrule(lr){2-4} \cmidrule(lr){5-6}
\textbf{Agent} & \textbf{Symmetric} & \textbf{Steep} & \textbf{Lopsided} & \textbf{Reduced prompt} & \textbf{No-loss rule removed} & \textbf{Total} \\
\midrule
GPT-4o-mini & 160 & 70 & 60 & 160 & 60 & 510 \\
Gemma & 100 & 90 & 60 & 100 & 62 & 412 \\
Gemini & 70 & 200 & 60 & 70 & 141 & 541 \\
Jev & 160 & 240 & 60 & 160 & 240 & 860 \\
Luna & 160 & 240 & 60 & 140 & 60 & 660 \\
\midrule
All agents & 650 & 840 & 300 & 630 & 563 & 2,983 \\
\bottomrule
\end{tabular}%
}
\vspace{4pt}\begin{minipage}{0.96\textwidth}\footnotesize\textit{Note:} Each benchmark trader: 1,000 runs per setting; benchmarks receive no prompt. Sample sizes set from a pilot of 10 runs per setting (excluded from the analysis) and fixed in a dated plan before the main data. Every agent completed the planned number of runs in every setting. Runs collected in interleaved order: run 1 of every setting, then run 2, and so on.\end{minipage}
\end{table}

\subsection*{3.5 Measures}

In a competitive market, as theory describes it, efficiency and the right price go together. The double auction can reveal erroneous behavior that such a market does not, because the institutions are different. It is simply a series of potential trades provided in random order, and one consequence is that two things can come apart: allocation and price. In the double auction, one can observe the right price and the right traders, or the wrong price and the wrong traders. One can also observe the right price and the wrong traders, or the wrong price and the right traders. We record what the agent or the benchmark does, to learn how much work the rules do in producing efficient outcomes through competitive prices. That is what the double auction reveals. The purpose of zero-intelligence traders is to strip traders of agency. Then, by comparing them with human or artificial agents, we can see what the rules do on their own.

Our most important measure is allocative efficiency, as it was for Smith and for Gode and Sunder. Efficient outcomes are the most economically rational results. Efficiency, as we define it, is the gains realized from the trade divided by the maximum possible gain. It is computed at the end of each period, and we average it over the run’s five periods. Efficiency could fall below zero, but only without the rule. Missing full efficiency tells us that some gains were lost, which is an indication, but not proof, of irrational trading.

The right price in these markets is the one that makes all market-clearing trades. We also measure price error: the average trading price, weighted by trades, versus the middle of the competitive range. So errors in opposite directions within a run cancel. The middle is 60 for symmetric, steep markets and 32.5 for lopsided markets.

Importantly, trades can be suboptimal: a buyer might value a good below its going price and still trade. An extramarginal trade is one by a trader who would sit out the efficient outcome. Both sides gain, but they use up a partner who would have made a better trade (Gode and Sunder 1997). The loss share is the share of trades in which a trader loses money. We count losing trades only when the rule is off, because the rule bars trading at a loss.

\subsection*{3.6 Analysis}

We fixed eight comparisons per agent in advance, each against a benchmark or against the agent itself in another setting (Table 4). The descriptive averages have 95\% intervals. Table 9 gives the verdicts on all 40 comparisons, with their estimates and intervals.

\begin{table}[htbp]
\centering
\small
\caption*{Table 4: The eight comparisons fixed in advance for each agent.}
\resizebox{\ifdim\width>\textwidth\textwidth\else\width\fi}{!}{%
\begin{tabular}{cp{0.24\textwidth}p{0.22\textwidth}p{0.24\textwidth}p{0.15\textwidth}}
\toprule
\textbf{No.} & \textbf{Measure} & \textbf{Setting} & \textbf{Compared with} & \textbf{Margin} \\
\midrule
1 & Efficiency & Symmetric & Zero-intelligence traders & 2 points \\
2 & Price error & Symmetric & Zero-intelligence traders & 2 price units \\
3 & Efficiency & Steep & Zero-intelligence traders & 2 points \\
4 & Price error & Steep & Zero-intelligence traders & 2 price units \\
5 & Improvement in price error (one-sided) & Lopsided & Zero-intelligence traders & 5 price units \\
6 & Loss-making quotes and trades & Symmetric, no-loss rule removed & Unconstrained random traders & 10\% tolerance \\
7 & Efficiency & Symmetric, standard vs. reduced prompt & The same agent & 2 points \\
8 & Efficiency, superiority & Symmetric & All five informed benchmarks & None (not powered) \\
\bottomrule
\end{tabular}%
}
\vspace{4pt}\begin{minipage}{0.96\textwidth}\footnotesize\textit{Note:} Settings use the standard prompt and the no-loss rule unless stated. Comparisons 1–4 and 7 have three verdicts. A comparison is equivalent if the interval lies entirely inside the margin, and materially higher or lower if it lies entirely beyond it. Otherwise it is unresolved. Each comparison is tested at 0.625\%, so an agent’s eight comparisons share a 5\% error rate—intervals: bootstrap-t, resampling runs (9,999 resamples). Agents are not compared with each other, and no adjustment is made between agents.\end{minipage}
\end{table}

\section*{4. Results}
\label{Results}

\webwidget{exp1-explorer}{figures/exp1_explorer_data.json}

\subsection*{4.1 Removing the no-loss rule}

Our most striking result is that, in the symmetric market, agent efficiency varies tremendously based on the no-loss rule. Without the rule, markets run from near collapse to nearly full market efficiency. Three of these agents lose fewer than five points, but GPT-4o-mini falls to about the level of unconstrained random traders (Table 5). It is a descriptive comparison, not one of the eight tested comparisons.

Now, who loses out in these exchanges? It is mostly sellers. GPT-4o-mini’s sellers lose money on 1,325 of the 1,911 trades they start, even though the prompt gives the consequence of each option. Jev’s sellers, though, never start a losing trade, out of 7,264. All 975 of Jev’s losing trades came when a buyer took a seller’s standing offer below cost. Note that the menus all run from low to high, so sellers’ losing prices come first, and dropping the rule lengthens the menu. We also asked the same question with the menu reversed using the no-loss rule. For all five agents, reversing the menu showed that choice is to some extent rank-dependent, although not entirely.\footnote{The change was large enough to meet our registered flag only for GPT-4o-mini, Gemma, and Gemini. The check used only markets with the no-loss rule, so it does not tell us what the order of prices does without the rule.} So we cannot separate judgment from presentation here. Comparison 6, fixed in advance, asks whether an agent keeps its loss-making quotes and trades below 10\% without the rule. We can show it only for Gemma. Gemini, Jev, and Luna make fewer loss-making quotes and trades than unconstrained random traders, but we cannot show that they stay below 10\%. For GPT-4o-mini, we can show neither.

\begin{table}[htbp]
\centering
\small
\caption*{Table 5: Symmetric-market efficiency with and without the no-loss rule.}
\resizebox{\ifdim\width>\textwidth\textwidth\else\width\fi}{!}{%
\begin{tabular}{lcccc}
\toprule
 & \multicolumn{3}{c}{\textbf{Efficiency}} &  \\
\cmidrule(lr){2-4}
\textbf{Agent} & \textbf{With the rule (\%)} & \textbf{Without the rule (\%)} & \textbf{Drop (points)} & \textbf{Trades with a loss, without the rule (\%)} \\
\midrule
Gemma & 95.8 & 92.2 & 3.6 & 0.1 \\
Gemini & 92.8 & 89.3 & 3.4 & 5.1 \\
Jev & 90.1 & 85.6 & 4.5 & 8.8 \\
Luna & 89.2 & 67.5 & 21.7 & 24.5 \\
GPT-4o-mini & 89.2 & 7.8 & 81.4 & 55.8 \\
\midrule
Zero-intelligence traders & 95.2 & 7.4 & 87.9 & 81.2 \\
\bottomrule
\end{tabular}%
}
\vspace{4pt}\begin{minipage}{0.96\textwidth}\footnotesize\textit{Note:} Drops are computed from unrounded efficiencies. Without the rule, the last row is the unconstrained random trader (Table 2), which picks from all prices.\end{minipage}
\end{table}

\subsection*{4.2 The reduced prompt}

The information we give the agents also matters, but again by different amounts for different agents. Hence the heterogeneity in our results. Compared with the reduced prompt, the standard prompt increases Luna’s efficiency by 4.4 points and Gemma’s by 18.4. It increases Gemini’s by 26.7 points and Jev’s by 83.2. GPT-4o-mini is unaffected. With the reduced prompt, Jev’s market nearly dies. We see about half a trade per period and 6.9\% efficiency. The buyers choose the lowest price on the menu, but the sellers ask for about 97. With GPT-4o-mini, we see equal efficiency but different shortfalls. It makes fewer trades with the reduced prompt, but more extramarginal ones with the standard prompt. Recall that the standard prompt adds the order book as well as each option’s consequence, and again, our design cannot separate them.

\subsection*{4.3 With the rules in place, market by market}

With the rule and the standard prompt, the range narrows, but not to zero. The sort of market still matters. In the symmetric market, GPT-4o-mini, Jev, and Luna are materially less efficient than zero-intelligence traders, by 6.1, 5.1, and 6.1 points. Their prices are also materially further from the competitive midpoint, by 5.1, 11.5, and 4.5 price units, respectively. Gemma is equivalent on both measures. Gemini is equivalent on price, even though its efficiency is unresolved (\uMinus{}2.5 points). The steep market is different. Four agents are materially less efficient, from Gemini at 3.4 points to Luna at 10.2. Gemma is unresolved at +1.8 points. Gemma and Gemini are equivalent on price, Jev is materially worse, and we could not resolve GPT-4o-mini or Luna. Comparison 8 concerns the symmetric market. It asks whether an agent is more efficient than all five informed benchmarks. We could not show it for any of the five, but we did not size the study to show it.

\subsection*{4.4 How the agents trade}

Similar market efficiency does not imply similar trading behavior (Table 6). The two GPT models, GPT-4o-mini and Luna, act like a greedy order-taker: about 9.3 trades per period, a third of them extramarginal, at about 89\% efficiency. By contrast, Gemma trades much like a zero-intelligence trader: 8.3 trades per period, 15.9\% of them extramarginal.

All five agents accept profitable offers more often than chance would, but this is not the same thing as realizing the market’s gains. Within each agent, runs that have more extramarginal trades will have lower efficiency (r = \uMinus{}0.78 to \uMinus{}0.86). The correlation evidence does not bear on whether the extramarginal trades cause the inefficiency. GPT-4o-mini had a shortfall of about 24.8 price units of gains per period, compared with zero-intelligence traders. Little of that is in untaken gains, which actually fall by 0.7; rather, it comes from completed trades worth less than the best available trades. Thus, there are two ways markets can lose efficiency. One is a failure to trade. The other is a suboptimal trade, which can either be positive but not maximal or, with the no-loss rule removed, negative.

\begin{table}[htbp]
\centering
\small
\caption*{Table 6: Symmetric-market trading volume and allocation (standard prompt, no-loss rule in place).}
\resizebox{\ifdim\width>\textwidth\textwidth\else\width\fi}{!}{%
\begin{tabular}{lccc}
\toprule
\textbf{Trader} & \textbf{Efficiency (\%)} & \textbf{Trades per period} & \textbf{Extramarginal trades (\%)} \\
\midrule
GPT-4o-mini & 89.2 & 9.3 & 31.8 \\
Luna & 89.2 & 9.2 & 31.4 \\
Jev & 90.1 & 9.0 & 28.4 \\
Gemini & 92.8 & 8.8 & 23.0 \\
Gemma & 95.8 & 8.3 & 15.9 \\
\midrule
Greedy order-taker & 88.3 & 9.3 & 32.2 \\
Zero-intelligence trader & 95.2 & 8.4 & 16.8 \\
Gjerstad–Dickhaut trader & 98.0 & 8.3 & 10.0 \\
\bottomrule
\end{tabular}%
}
\end{table}

\subsection*{4.5 Finding the price in a lopsided market}

Now let us consider the one case where several of the agents beat zero-intelligence traders: finding the price in a lopsided market. In a lopsided market, supply and demand are out of balance. In ours, twelve trades are efficient, and the competitive price, 32 to 33, falls between two prices on the grid. Here, zero-intelligence traders miss the competitive price by 11.8 units (Table 7). GPT-4o-mini misses by only 1.1, better than the Gjerstad–Dickhaut trader’s 2.3, and Luna misses by 4.2. Jev misses by 5.8, a result that holds on this grid only. Gemma misses by 8.0, but its gain over zero-intelligence traders falls below the 5-unit margin. Gemini misses by 12.2, and that comparison is unresolved.

Zero-intelligence traders’ prices here sit well above the competitive midpoint. So the agents that put downward pressure on prices appear to be accurate here but inaccurate in the symmetric market. On a finer price grid, Jev’s gain shrinks below the margin. Gemini’s result goes the other way: it reverses. The results for GPT-4o-mini, Luna, and Gemma agree across the two grids.

\begin{table}[htbp]
\centering
\small
\caption*{Table 7: Lopsided-market price error (distance of the mean trade price from the competitive midpoint).}
\resizebox{\ifdim\width>\textwidth\textwidth\else\width\fi}{!}{%
\begin{tabular}{lccl}
\toprule
\textbf{Trader} & \textbf{Price error (price units)} & \textbf{Change from zero-intelligence traders} & \textbf{Decision} \\
\midrule
GPT-4o-mini & 1.1 & \uMinus{}10.7 & materially better \\
Luna & 4.2 & \uMinus{}7.6 & materially better \\
Jev & 5.8 & \uMinus{}6.0 & materially better, on this grid only \\
Gemma & 8.0 & \uMinus{}3.8 & better, below the 5-unit margin \\
Gemini & 12.2 & +0.4 & unresolved \\
\midrule
Gjerstad–Dickhaut trader & 2.3 & — & benchmark \\
Zero-intelligence trader & 11.8 & — & benchmark \\
\bottomrule
\end{tabular}%
}
\end{table}

\section*{5. What the results do and do not show}
\label{Limitations}

The first limitation of our findings is that our five agents are not a random sample of AI models, and Jev is distinctive in its behavior. So we did not pool them, and we did not test agents against each other. For similar reasons, we cannot rank them. There are no criteria by which to rank them without considerable controversy.

We put all our plans, along with their dates, in our repository, and we had no public preregistration. The dated private plans protect against wishful tampering, though not in every case; as noted, we did add Luna after we saw the results of the first four. It was not owing to those results that we added it. We added it because it is a current model, and it answered in the required format with its reasoning turned off. Luna’s own plan was established before its main runs. Still, we limited Luna by turning off its reasoning, as we did for Gemma and Gemini. We do not know how Luna acts with reasoning on, and this would be a fair complaint against our use of Luna.

Further limitations remain: the agents had no memory, so there was no opportunity to learn. Smith (1976) proposed to incentivize people to act on their assigned values by paying them in accordance with those values. The values and costs that we provided through our prompts are mere statements. A stated value is weaker evidence than a paid one because there could be cheap talk. That is, someone could state the value but not act on it. So agents that observe the no-loss rule might merely follow the prompt’s instructions to maximize their earnings. They might not be acting in submission to their values. If a prompt leads them to act in a manner contrary to values they would otherwise exhibit, then agent values may be transient. Further, we do not know why agents traded as they did, though the battery of simulations may shed light on the variety and consistency of behaviors, because we cannot infer decision rules from outcomes alone.\footnote{Some smaller qualifications remain. They concern checks at temperature zero, Jev’s departure from its planned decoding check, and some ambiguous replies.}

\section*{6. Conclusion}
\label{Conclusion}

Let us review our results. With the no-loss rule and the standard prompt, five different agents trade in the symmetric market. Their efficiency ranges from 89.2\% to 95.8\%, against 95.2\% for zero-intelligence traders. Three of the agents are materially less efficient. In the steep market, four of the five agents fall short of zero-intelligence traders’ efficiency by three to ten points. When we drop the no-loss rule, however, efficiency ranges widely, from 7.8\% to 92.2\% (Table 5). Dropping it costs one agent 3.4 points and another 81.4. The reduced prompt nearly destroys one market (6.9\%), though it barely affects another.

However, similar market efficiency does not imply similar trading behavior. Two of our agents act like greedy order-takers, and a third trades much like a zero-intelligence trader. In the lopsided market, GPT-4o-mini and Luna beat zero-intelligence traders at finding the price. Prices generated by GPT-4o-mini are closer to the predicted, efficient price than for Gjerstad–Dickhaut. The downward pressure they place on prices aids them here, but it hurts them in the symmetric market. That is why we report results agent by agent and do not assume that a result for one agent holds for another.

Beyond the findings, we offer an interpretation. We argue that Gode and Sunder’s insight extends to these agents, but with an important new point. Rules indeed do much of the work in achieving market efficiency. But how much work they do depends on the agent, in a way that may not hold for human beings. The no-loss rule, for instance, sits inside one agent but outside another. That illustrates that the boundary between agent and rule is a design choice for the experimenter. It may sound strange, but while not all institutions are agents, it would not be far from the truth to say that all agents are institutions. In a sense, agents are layers of rule systems, institutions all the way down.

Here is what it suggests: agent economics is institutional economics, or rather, it is useful to think of it in this manner. We expect this reorientation to aid those who seek to understand agent behavior. It may also aid those who want to shape that behavior, through both the agents’ internal rules and the external rules governing their interaction.

Our next project is to explore markets with agents that have memory and can plan ahead. We will also explore markets where agents can copy themselves. Can they leverage that capacity, one of their most important, to improve their economic power? As we said, our findings are limited. But we hope to lay the foundation, both methodological and empirical, for the systematic study of agentic markets.

\section*{Data and code availability}
\label{DataAndCodeAvailability}

The baseAgent framework used in this paper is publicly available at \url{https://github.com/jlcatonjr/baseAgent}. The run records and event-journal archives behind this paper are not yet public. The dated reporting packages contain reproduction scripts, aggregate summaries, seeds, software-session records and source and output hashes. On journal publication, we will release the specification, the frozen plans and the analysis output. The run journals contain the models’ replies, so we will release them only as far as the providers’ terms allow.

\section*{Acknowledgments}
\label{Acknowledgments}

This study was made possible by generous grants from the Institute for Humane Studies and the Acton Institute.

\section*{References}
\label{Bibliography}

\begingroup
\sloppy
\setlength{\parskip}{6pt}
\setlength{\parindent}{0pt}
\noindent\hangindent=2em\hangafter=1 Agrawal, Kushal, Verona Teo, Juan J. Vazquez, Sudarsh Kunnavakkam, Vishak Srikanth, and Andy Liu. 2025. “Evaluating LLM Agent Collusion in Double Auctions.” arXiv:2507.01413. \url{https://arxiv.org/abs/2507.01413}.

\noindent\hangindent=2em\hangafter=1 Aher, Gati V., Rosa I. Arriaga, and Adam Tauman Kalai. 2023. “Using Large Language Models to Simulate Multiple Humans and Replicate Human Subject Studies.” \emph{Proceedings of Machine Learning Research} 202: 337–371. \url{https://proceedings.mlr.press/v202/aher23a.html}.

\noindent\hangindent=2em\hangafter=1 Alchian, Armen A. 1950. “Uncertainty, Evolution, and Economic Theory.” \emph{Journal of Political Economy} 58 (3): 211–221. \url{https://doi.org/10.1086/256940}.

\noindent\hangindent=2em\hangafter=1 Axtell, Robert L. 2007. “What Economic Agents Do: How Cognition and Interaction Lead to Emergence and Complexity.” \emph{The Review of Austrian Economics} 20 (2): 105–122. \url{https://doi.org/10.1007/s11138-007-0021-5}.

\noindent\hangindent=2em\hangafter=1 Becker, Gary S. 1962. “Irrational Behavior and Economic Theory.” \emph{Journal of Political Economy} 70 (1): 1–13. \url{https://www.jstor.org/stable/1827018}.

\noindent\hangindent=2em\hangafter=1 Caton, James. 2026. \emph{baseAgent}. Versions 0.1.0, 0.2.3, 0.2.6, 0.2.7 and 0.2.9. Software, private repository (public access planned with release 1.4.0). Version/commit assignments are given in Appendix A.11. \url{https://github.com/jlcatonjr/baseAgent}.

\noindent\hangindent=2em\hangafter=1 Chamberlin, Edward H. 1948. “An Experimental Imperfect Market.” \emph{Journal of Political Economy} 56 (2): 95–108. \url{https://doi.org/10.1086/256654}.

\noindent\hangindent=2em\hangafter=1 Chen, Yiting, Tracy Xiao Liu, You Shan, and Songfa Zhong. 2023. “The Emergence of Economic Rationality of GPT.” \emph{Proceedings of the National Academy of Sciences} 120 (51): e2316205120. \url{https://doi.org/10.1073/pnas.2316205120}.

\noindent\hangindent=2em\hangafter=1 Chupilkin, Maxim. 2026. “Artificial Institutions: How Institutional Design Shapes LLM Simulations.” arXiv:2608.04020. \url{https://arxiv.org/abs/2608.04020}.

\noindent\hangindent=2em\hangafter=1 Church, Alonzo. 1936. “A Note on the Entscheidungsproblem.” \emph{Journal of Symbolic Logic} 1 (1): 40–41. \url{https://doi.org/10.2307/2269326}.

\noindent\hangindent=2em\hangafter=1 Cliff, Dave, and Janet Bruten. 1997. \emph{Minimal-Intelligence Agents for Bargaining Behaviors in Market-Based Environments}. Technical Report HPL-97-91. Hewlett-Packard Laboratories, August. \url{https://shiftleft.com/mirrors/www.hpl.hp.com/techreports/97/HPL-97-91.pdf}.

\noindent\hangindent=2em\hangafter=1 Denzau, Arthur T., and Douglass C. North. 1994. “Shared Mental Models: Ideologies and Institutions.” \emph{Kyklos} 47 (1): 3–31. \url{https://doi.org/10.1111/j.1467-6435.1994.tb02246.x}.

\noindent\hangindent=2em\hangafter=1 Fish, Sara, Yannai A. Gonczarowski, and Ran I. Shorrer. 2024. “Algorithmic Collusion by Large Language Models.” arXiv:2404.00806v1. \url{https://arxiv.org/abs/2404.00806v1}.

\noindent\hangindent=2em\hangafter=1 Gjerstad, Steven, and John Dickhaut. 1998. “Price Formation in Double Auctions.” \emph{Games and Economic Behavior} 22 (1): 1–29. \url{https://doi.org/10.1006/game.1997.0576}.

\noindent\hangindent=2em\hangafter=1 Gjerstad, Steven, and Jason M. Shachat. 2007. “Individual Rationality and Market Efficiency.” Krannert Graduate School of Management, Institute for Research in the Behavioral, Economic, and Management Sciences, Purdue University, Paper No. 1204.

\noindent\hangindent=2em\hangafter=1 Gjerstad, Steven, and Jason Shachat. 2021. “Individual Rationality and Market Efficiency.” \emph{Nonlinear Dynamics, Psychology, and Life Sciences} 25 (4): 395–406.

\noindent\hangindent=2em\hangafter=1 Gode, Dhananjay K., and Shyam Sunder. 1993. “Allocative Efficiency of Markets with Zero-Intelligence Traders: Market as a Partial Substitute for Individual Rationality.” \emph{Journal of Political Economy} 101 (1): 119–137. \url{https://doi.org/10.1086/261868}.

\noindent\hangindent=2em\hangafter=1 Gode, Dhananjay K., and Shyam Sunder. 1997. “What Makes Markets Allocationally Efficient?” \emph{The Quarterly Journal of Economics} 112 (2): 603–630. \url{https://doi.org/10.1162/003355397555307}.

\noindent\hangindent=2em\hangafter=1 Gödel, Kurt. 1931. “Über formal unentscheidbare Sätze der Principia Mathematica und verwandter Systeme I.” \emph{Monatshefte für Mathematik und Physik} 38: 173–198. \url{https://doi.org/10.1007/BF01700692}.

\noindent\hangindent=2em\hangafter=1 Horton, John J. 2023. “Large Language Models as Simulated Economic Agents: What Can We Learn from Homo Silicus?” arXiv:2301.07543v1. \url{https://arxiv.org/abs/2301.07543v1}.

\noindent\hangindent=2em\hangafter=1 Imas, Alex, Andrew Koh, and Shane Legg. 2026. “Organizing Intelligence.” arXiv:2611.05417v1 [econ.TH]. \url{https://arxiv.org/abs/2611.05417}.

\noindent\hangindent=2em\hangafter=1 Jia, Jingru, and Zehua Yuan. 2024. “An Experimental Study of Competitive Market Behavior Through LLMs.” arXiv:2409.08357. \url{https://arxiv.org/abs/2409.08357}.

\noindent\hangindent=2em\hangafter=1 Kahneman, Daniel. 2003. “Maps of Bounded Rationality: Psychology for Behavioral Economics.” \emph{American Economic Review} 93 (5): 1449–1475. \url{https://doi.org/10.1257/000282803322655392}.

\noindent\hangindent=2em\hangafter=1 Kazil, Jackie, David Masad, and Andrew Crooks. 2020. “Utilizing Python for Agent-Based Modeling: The Mesa Framework.” In \emph{Social, Cultural, and Behavioral Modeling: 13th International Conference, SBP-BRiMS 2020}, edited by Robert Thomson, Halil Bisgin, Christopher Dancy, Ayaz Hyder, and Muhammad Hussain, Lecture Notes in Computer Science 12268, 308–317. Cham: Springer. \url{https://doi.org/10.1007/978-3-030-61255-9_30}.

\noindent\hangindent=2em\hangafter=1 Lopez-Lira, Alejandro. 2025. “Can Large Language Models Trade? Testing Financial Theories with LLM Agents in Market Simulations.” arXiv:2504.10789v1. \url{https://arxiv.org/abs/2504.10789v1}.

\noindent\hangindent=2em\hangafter=1 Masad, David, and Jacqueline Kazil. 2015. “Mesa: An Agent-Based Modeling Framework.” In \emph{Proceedings of the 14th Python in Science Conference}, 51–58. \url{https://doi.org/10.25080/majora-7b98e3ed-009}.

\noindent\hangindent=2em\hangafter=1 Mesa Team. 2026. \emph{Mesa-LLM}. Version 0.3.2. Software. \url{https://github.com/mesa/mesa-llm}.

\noindent\hangindent=2em\hangafter=1 Miller, Mark S., and K. Eric Drexler. 1988. “Markets and Computation: Agoric Open Systems.” In \emph{The Ecology of Computation}, edited by Bernardo A. Huberman, 133–176. Amsterdam: Elsevier Science Publishers / North-Holland. \url{https://pdf.stafforini.com/miller-1988-markets-computation-agoric.pdf}.

\noindent\hangindent=2em\hangafter=1 Miller, Mark S., Ka-Ping Yee, and Jonathan Shapiro. 2003. \emph{Capability Myths Demolished}. Technical Report SRL2003-02. Systems Research Laboratory, Johns Hopkins University. \url{https://papers.agoric.com/papers/capability-myths-demolished/abstract/}.

\noindent\hangindent=2em\hangafter=1 North, Douglass C. 1990. \emph{Institutions, Institutional Change and Economic Performance}. Cambridge: Cambridge University Press.

\noindent\hangindent=2em\hangafter=1 OpenRouter. 2026. “Jev Documentation: Using the TypeSafe Decision Model on OpenRouter.” Accessed November 20, 2026. \url{https://openrouter.ai/docs/guides/community/jev}.

\noindent\hangindent=2em\hangafter=1 Rust, John, John H. Miller, and Richard Palmer. 1994. “Characterizing Effective Trading Strategies: Insights from a Computerized Double Auction Tournament.” \emph{Journal of Economic Dynamics and Control} 18 (1): 61–96. \url{https://doi.org/10.1016/0165-1889(94)90069-8}.

\noindent\hangindent=2em\hangafter=1 Simon, Herbert A. 1990. “Invariants of Human Behavior.” \emph{Annual Review of Psychology} 41: 1–19.

\noindent\hangindent=2em\hangafter=1 Smith, Vernon L. 1962. “An Experimental Study of Competitive Market Behavior.” \emph{Journal of Political Economy} 70 (2): 111–137. \url{https://doi.org/10.1086/258609}.

\noindent\hangindent=2em\hangafter=1 Smith, Vernon L. 1976. “Experimental Economics: Induced Value Theory.” \emph{American Economic Review} 66 (2): 274–279.

\noindent\hangindent=2em\hangafter=1 Smith, Vernon L. 1982a. “Markets as Economizers of Information: Experimental Examination of the ‘Hayek Hypothesis.’” \emph{Economic Inquiry} 20 (2): 165–179. \url{https://doi.org/10.1111/j.1465-7295.1982.tb01149.x}.

\noindent\hangindent=2em\hangafter=1 Smith, Vernon L. 1982b. “Microeconomic Systems as an Experimental Science.” \emph{American Economic Review} 72 (5): 923–955.

\noindent\hangindent=2em\hangafter=1 Smith, Vernon L. 1991. “Rational Choice: The Contrast between Economics and Psychology.” \emph{Journal of Political Economy} 99 (4): 877–897. \url{https://doi.org/10.1086/261782}.

\noindent\hangindent=2em\hangafter=1 Smith, Vernon L. 2003. “Constructivist and Ecological Rationality in Economics.” \emph{American Economic Review} 93 (3): 465–508. \url{https://doi.org/10.1257/000282803322156954}.

\noindent\hangindent=2em\hangafter=1 Smith, Vernon L. 2008. \emph{Rationality in Economics: Constructivist and Ecological Forms}. New York: Cambridge University Press.

\noindent\hangindent=2em\hangafter=1 Struski, Pawel, Jakub Swistak, Inez Okulska, and Przemyslaw Biecek. 2026. “Competitive Market Behavior of LLMs.” arXiv:2609.02580. \url{https://arxiv.org/abs/2609.02580}.

\noindent\hangindent=2em\hangafter=1 Sunder, Shyam. 2004. “Markets as Artifacts: Aggregate Efficiency from Zero-Intelligence Traders.” In \emph{Models of a Man: Essays in Memory of Herbert A. Simon}, edited by Mie Augier and James G. March, 501–519. Cambridge, MA: MIT Press. \url{https://doi.org/10.7551/mitpress/4709.003.0047}.

\noindent\hangindent=2em\hangafter=1 ter Hoeven, Ewout, Jan Kwakkel, Vincent Hess, Thomas Pike, Boyu Wang, rht, and Jackie Kazil. 2025. “Mesa 3: Agent-Based Modeling with Python in 2025.” \emph{Journal of Open Source Software} 10 (107): 7668. \url{https://doi.org/10.21105/joss.07668}.

\noindent\hangindent=2em\hangafter=1 Turing, Alan M. 1936. “On Computable Numbers, with an Application to the Entscheidungsproblem.” \emph{Proceedings of the London Mathematical Society}, ser. 2, 42 (1): 230–265. \url{https://doi.org/10.1112/plms/s2-42.1.230}.

\noindent\hangindent=2em\hangafter=1 TypeSafe. 2026. “System One.” TypeSafe documentation. Accessed November 20, 2026. \url{https://docs.typesafe.ai/concepts/system-one}.

\noindent\hangindent=2em\hangafter=1 von Neumann, John. 1966. \emph{Theory of Self-Reproducing Automata}. Edited by Arthur W. Burks. Urbana: University of Illinois Press.

\endgroup

\clearpage
\section*{Appendix tables}
\label{AppendixTables}

\begin{table}[htbp]
\centering
\small
\caption*{Table 8: Values and costs in the three markets.}
\resizebox{\ifdim\width>\textwidth\textwidth\else\width\fi}{!}{%
\begin{tabular}{p{0.15\textwidth}p{0.39\textwidth}p{0.39\textwidth}}
\toprule
\textbf{Market} & \textbf{Buyers’ values, highest to lowest} & \textbf{Sellers’ costs, lowest to highest} \\
\midrule
Symmetric & \makecell[l]{110, 103, 96, 89, 82, 75, 68, 61, \\ \relax 54, 47, 40, 33, 26, 19, 12} & \makecell[l]{10, 17, 24, 31, 38, 45, 52, 59, \\ \relax 66, 73, 80, 87, 94, 101, 108} \\
\addlinespace[4pt]
Steep & \makecell[l]{110, 95, 80, 65, 50, 47, 44, 41, \\ \relax 38, 35, 32, 29, 26, 23, 20} & \makecell[l]{10, 25, 40, 55, 70, 73, 76, 79, \\ \relax 82, 85, 88, 91, 94, 97, 100} \\
\addlinespace[4pt]
Lopsided & \makecell[l]{110, 103, 96, 89, 82, 75, 68, 61, \\ \relax 54, 47, 40, 33, 26, 19, 12} & \makecell[l]{10, 12, 14, 16, 18, 20, 22, 24, \\ \relax 26, 28, 30, 32, 34, 36, 38} \\
\bottomrule
\end{tabular}%
}
\end{table}

\begin{table}[htbp]
\centering
\small
\caption*{Table 9: The verdicts on all 40 comparisons.}
\resizebox{\ifdim\width>\textwidth\textwidth\else\width\fi}{!}{%
\begin{tabular}{p{0.23\textwidth}ccccc}
\toprule
\textbf{Comparison} & \textbf{GPT-4o-mini} & \textbf{Gemma} & \textbf{Gemini} & \textbf{Jev} & \textbf{Luna} \\
\midrule
1. Efficiency, symmetric & \makecell[c]{materially lower \\ \relax \uMinus{}6.1 \\ \relax [\uMinus{}6.7, \uMinus{}5.4]} & \makecell[c]{equivalent \\ \relax +0.6 \\ \relax [+0.0, +1.0]} & \makecell[c]{unresolved \\ \relax \uMinus{}2.5 \\ \relax [\uMinus{}3.4, \uMinus{}1.7]} & \makecell[c]{materially lower \\ \relax \uMinus{}5.1 \\ \relax [\uMinus{}5.7, \uMinus{}4.5]} & \makecell[c]{materially lower \\ \relax \uMinus{}6.1 \\ \relax [\uMinus{}6.8, \uMinus{}5.4]} \\
\addlinespace[4pt]
2. Price error, symmetric & \makecell[c]{materially higher \\ \relax +5.1 \\ \relax [+4.7, +5.5]} & \makecell[c]{equivalent \\ \relax \uMinus{}0.3 \\ \relax [\uMinus{}0.6, \uMinus{}0.1]} & \makecell[c]{equivalent \\ \relax +1.0 \\ \relax [+0.5, +1.5]} & \makecell[c]{materially higher \\ \relax +11.5 \\ \relax [+11.0, +11.9]} & \makecell[c]{materially higher \\ \relax +4.5 \\ \relax [+4.0, +5.0]} \\
\addlinespace[4pt]
3. Efficiency, steep & \makecell[c]{materially lower \\ \relax \uMinus{}8.2 \\ \relax [\uMinus{}10.2, \uMinus{}6.4]} & \makecell[c]{unresolved \\ \relax +1.8 \\ \relax [+0.8, +2.8]} & \makecell[c]{materially lower \\ \relax \uMinus{}3.4 \\ \relax [\uMinus{}4.5, \uMinus{}2.5]} & \makecell[c]{materially lower \\ \relax \uMinus{}7.8 \\ \relax [\uMinus{}8.7, \uMinus{}6.8]} & \makecell[c]{materially lower \\ \relax \uMinus{}10.2 \\ \relax [\uMinus{}11.1, \uMinus{}9.3]} \\
\addlinespace[4pt]
4. Price error, steep & \makecell[c]{unresolved \\ \relax +2.1 \\ \relax [+1.5, +2.8]} & \makecell[c]{equivalent \\ \relax +0.2 \\ \relax [\uMinus{}0.2, +0.6]} & \makecell[c]{equivalent \\ \relax +1.3 \\ \relax [+0.9, +1.7]} & \makecell[c]{materially higher \\ \relax +7.2 \\ \relax [+6.8, +7.6]} & \makecell[c]{unresolved \\ \relax +1.9 \\ \relax [+1.6, +2.3]} \\
\addlinespace[4pt]
5. Price error, lopsided & \makecell[c]{materially better \\ \relax \uMinus{}10.7 \\ \relax [\uMinus{}11.1, \uMinus{}10.3]} & \makecell[c]{better \\ \relax \uMinus{}3.8 \\ \relax [\uMinus{}4.2, \uMinus{}3.3]} & \makecell[c]{unresolved \\ \relax +0.4 \\ \relax [\uMinus{}0.1, +0.8]} & \makecell[c]{materially better \\ \relax \uMinus{}6.0 \\ \relax [\uMinus{}6.5, \uMinus{}5.6]} & \makecell[c]{materially better \\ \relax \uMinus{}7.6 \\ \relax [\uMinus{}8.3, \uMinus{}7.0]} \\
6. Losing quotes and trades, rule off & not shown & disciplined & partly disciplined & partly disciplined & partly disciplined \\
\addlinespace[4pt]
7. Efficiency, standard vs. reduced prompt & \makecell[c]{equivalent \\ \relax +0.0 \\ \relax [\uMinus{}0.8, +0.9]} & \makecell[c]{materially higher \\ \relax +18.4 \\ \relax [+17.3, +19.4]} & \makecell[c]{materially higher \\ \relax +26.7 \\ \relax [+25.0, +28.3]} & \makecell[c]{materially higher \\ \relax +83.2 \\ \relax [+82.2, +84.2]} & \makecell[c]{materially higher \\ \relax +4.4 \\ \relax [+3.2, +5.6]} \\
8. Above all five informed benchmarks & not shown & not shown & not shown & not shown & not shown \\
\bottomrule
\end{tabular}%
}
\vspace{4pt}\begin{minipage}{0.96\textwidth}\footnotesize\textit{Note:} Differences are agent minus comparator: percentage points for efficiency (comparisons 1, 3, and 7) and price units for price error (2, 4, and 5). For price error, positive means further from the competitive price than zero-intelligence traders. Brackets are 99.375\% intervals, the level used to call a difference material. Equivalence is judged on a 98.75\% interval, not shown. “Materially better” and “better” in comparison 5 mean closer to the competitive price, by more than five units or by any amount.\end{minipage}
\end{table}

\end{document}